\documentclass[runningheads]{llncs}

\usepackage[T1]{fontenc}
\usepackage{lmodern}   
\usepackage{amsmath,amssymb}
\usepackage{booktabs}
\usepackage{array}
\usepackage{graphicx}
\usepackage{microtype}
\usepackage{url}
\usepackage[hidelinks]{hyperref}
\usepackage{enumitem}
\usepackage{tikz}
\usetikzlibrary{arrows.meta,positioning,shapes.geometric}
\usepackage{pgfplots}
\pgfplotsset{compat=1.18}
\newcommand{\Prb}{\operatorname{Pr}}

\title{Stratified Oligopoly in Ethereum Block Building:\\
A Stable Core and a Reordering Fringe}
\titlerunning{Stratified Oligopoly in Ethereum Block Building}

\author{Ben Kaefer \and
Saleh Hashemseresht \and
Mohsen Pourpouneh}

\authorrunning{B. Kaefer et al.}

\institute{Maastricht University, Maastricht, The Netherlands\\
\email{b.kaefer@student.maastrichtuniversity.nl}\\
\email{saleh.hashemseresht@maastrichtuniversity.nl}\\
\email{m.pourpouneh@maastrichtuniversity.nl}}

\begin{document}
\maketitle

\begin{abstract}
A small number of builders produce most Ethereum blocks, but aggregate market shares obscure how their positions vary across payment conditions. We analyze $1.05$ million relay-delivered blocks over six months, $327.3$ million bid submissions, and direct coinbase payments observed in winning blocks. Grouping winning blocks by realized direct payment into dust, small, medium, and high regimes, reveals a stable top tier and a reordering lower tier.
In the pooled sample, Titan and Flashbots/BuilderNet remain first and second in every regime, while the relative ordering of the five smaller builders changes substantially. Bid data also reveal distinct patterns: some builders submit many candidate signatures, whereas Quasar submits fewer but changes block hashes more often within a signature, consistent with more frequent repricing of similar candidates. Among payment-relationship switches, recent builder share is positively associated with becoming the new primary recipient: doubling share is associated with $63.2\%$ higher destination odds under raw payments and $28.9\%$ after adjustment for builder wins. The evidence is descriptive because payment regimes and relationships are observed only in winning blocks and the bid panel covers one week.
\end{abstract}

\section{Introduction}
\label{sec:intro}

Ethereum operates in $12$-second slots, and for each slot one validator is selected to propose a block. Most of the validators do not build the blocks themselves. Instead, specialized builders assemble transactions and submit bids through
relays using the MEV-Boost middleware. In this setting, the selected validator, called the \textit{proposer}, normally chooses the highest eligible bid without knowing the block's contents first. This arrangement is known as proposer-builder separation (PBS). Another group of actors, called searchers, look for profitable opportunities from including, excluding, or ordering
transactions, commonly referred to as maximal extractable value (MEV), and may send transactions or bundles to builders.

Since PBS became widespread, the builder market has been concentrated, with a few builders producing most blocks. In our sample of six months, Titan produces $47.2\%$ of relay-delivered blocks, Flashbots/BuilderNet $31.1\%$, and Quasar $14.5\%$, which overall, is $92.7\%$ of the total blocks. Aggregate market shares, however, can hide the conditions under which smaller builders are competitive. A builder can have a small share, but be more competitive depending on the level of direct
payment in the winning block. Builders can also differ in how they
construct and revise bids and in the payment relationships they receive from paying addresses.

We use the term \emph{stratified oligopoly} for a market that is concentrated overall, but where participants hold different relative positions across market strata. The term earns its place only if differences across market strata can be measured and provide information beyond the Herfindahl-Hirschman index (HHI).

Our results show that aggregate concentration coexists with substantial rank variation among smaller builders. In the pooled six-month sample, Titan and Flashbots/BuilderNet rank first and second in all four direct-payment regimes and together account for $78.2\%$ of blocks. Among the five smaller builders, which account for $19.4\%$ of blocks, nine of the ten possible pairs change order across regimes. Flashbots/BuilderNet's lead over the strongest smaller builder is also much narrower in dust and high-payment blocks than in the two middle regimes. The pooled ordering does not hold in every subperiod: bobthebuilder overtakes Flashbots/BuilderNet among high-payment blocks in the later period.

Our analysis covers payment relationships, bidding behavior within auctions, and market structure. At the payment relationship level, we test whether builders that win more blocks are more likely to attract future payment relationships, as suggested by models of builder centralization. A payment is visible only when its builder wins, so
frequent winners have more opportunities for a relationship to appear in our
data. We track changes in each address’s primary payment recipient between consecutive usable days and, conditional on a change, estimate the association between a builder’s recent block share and its probability of becoming the new recipient. Using raw payments, the coefficient on recent block share is $0.715$, and $0.380$ after normalizing payments by daily builder wins under the same controls, and $0.366$ with directed source-destination effects. All three estimates are positive, but their difference shows that the magnitude is sensitive to the treatment of winner exposure. The estimates are descriptive and do not identify intended routing. Considering the bidding behavior within auctions, we study $327.3$ million bid records from five relay
feeds. Within each builder public key and slot, we group bids with the same parent hash, transaction count, and gas used into candidate signatures and count the distinct block hashes within each signature. This separates broad candidate construction from repeated updates to similar candidates. We treat the resulting ratio as a proxy for probable repricing, not as an exact count of price-only revisions. Finally, at the market structure, the regime analysis identifies a stable core, a reordering fringe, and a regime-dependent gap among them.

Across these three levels, we keep the interpretation deliberately limited.
We do not claim that the regimes reveal innate builder expertise. Also, a
coarse signature does not reveal the exact transaction set, and an observed
payment does not necessarily mean that a searcher routed exclusively to that builder.
Our results describe differences in market structure, bidding behavior, and
payment relationships rather than explain what causes them.

The rest of this paper is orgnized as follows: Section~\ref{sec:related} reviews related work, and Section~\ref{sec:data} describes the data and measurements. Sections~\ref{sec:regimes} to \ref{sec:relationships} examine concentration and builder ranks across payment regimes, differences in candidate construction and probable repricing, and the association between recent builder share and payment-recipient transitions, respectively. Section~\ref{sec:limitations} discusses the limitations. Finally, Section~\ref{sec:sec_conclusion} concludes the paper.

\section{Related Work} \label{sec:related}

Previous studies show that Ethereum block building is highly concentrated and examine the factors causing  concentration and its consequences~\cite{heimbach2023,yang2025}. Gupta et al.~\cite{gupta2023} show that private order flow can make top-of-block MEV more valuable, and that HFT-linked builders win more often following larger exchange-price movements immediately before block production. Öz et al.~\cite{oz2024} study how builder market share and profitability are associated with differences in order flow and bidding behavior. They also show that builders receive different mixtures of order-flow types. 

Builder heterogeneity is therefore established and we do not claim to discover it. Yang et al.~\cite{yang2025}, stratify auctions by MEV magnitude and find that competitiveness falls as slot
MEV rises. This is the closest to our regime analysis: they divide slots into winning-bid tiers and compare inequality in block-building capacity for top, middle, and tail builders. Zhang et al.~\cite{zhang2026} classify exclusive and non-atomic flows and separate dominant, influential and niche builder archetypes. They classify builders as dominant, 
influential, or niche from their historical peak share and compare their
revenue composition over time. Stichler~\cite{stichler2025} compares builders
between low and high base-fee-volatility periods. Our conditioning and outcome
are different. We report the distribution of builders \emph{within} bins of
realized direct payment, then test every focal-builder pair for a rank
reversal. This produces the narrower core--fringe result: the two current market
leaders keep their ranks in every direct-payment regime of the pooled table,
while nine of ten possible pairs within the five-builder fringe reverse.

Prior work characterizes MEV-Boost bidding through bid timing, cancellations, update lag, and bids per slot, and examines whether proposers can benefit from waiting for better bids~\cite{timebribe2023,oz2024}. These measures do not distinguish between constructing different candidate blocks and repeatedly updating similar candidates. We complement them by grouping bids that share a parent hash, transaction count, and gas used. Block-hash changes within these coarse candidate signatures are consistent with updates to similar candidates, including repricing, but do not identify price-only revisions.

In the models of Capponi et al.~\cite{capponi2024} and
Wang et al.~\cite{wang2025}, private flow can help a builder win, while
winning can in turn attract more flow. Gupta et al.~\cite{gupta2023} focus
instead on what happens within a slot, where private block-body flow and
top-of-block MEV interact. Wu et
al.~\cite{wu2025strategies} show that bidding strategies alone can sustain
oligopoly. These papers motivate our test, but their mechanisms are not all a
common proportional transition rule and we do not treat them as such.

Empirical work already maps searcher--builder links. Wu et
al.~\cite{wu2025cex} measure the distribution of 19 labeled CEX--DEX searchers'
volume across builders, identify exclusive pairs, and document feedback between
one searcher and Titan's market share. We ask a different question: among all
$10,488$ paying addresses visible in our panel, where does the primary realized
payment recipient move from one usable day to the next, and how is the
destination associated with recent builder share? An address is not necessarily
a searcher entity, so this broader coverage comes with a weaker unit of
identification.

Payment-recipient transitions are difficult to interpret because a mined block reveals payments received by the winning builder but not the contents of losing proposals. Pahari and Canidio~\cite{pahari2025} overcome this for an eight-minute experiment containing both winning and losing proposed blocks, and show that transaction exclusivity and exclusive routing are different objects. Their window contains
$28$ bidding cycles, so it cannot observe a relationship moving; our panel is less complete within an auction and $178$ days long. The per-win adjustment is
intended to reduce the first-order exposure advantage before we measure
between-day movement, but it does not remove winner conditioning.

Our contributions are three specific measurements that complement prior work:
i) pairwise builder-rank reversals across realized direct-payment regimes, separating a stable core from a reordering fringe and measuring the changing gap
between them; (ii) candidate breadth separately from probable repricing of similar candidates in the bid stream; and (iii) the association between recent builder share and the destination of moving payment relationships under raw and per-win payment definitions. 

\section{Data and Measurements}
\label{sec:data}

\subsection{Data Sources and Sample Construction}
\label{sec:panels}

The observation window is 1 October 2025 until 31 March 2026. Execution traces
are unavailable on $7$, $8$, $9$ and,  $14$ December, so those dates are removed, leaving $178$ days. We collect $1,116,031$ payloads from Flashbots, Ultrasound, Titan, bloXroute Max-Profit, bloXroute Regulated, Agnostic, and Aestus. The same slot-block-hash payload seen on several relays is counted once. Removing
the four trace-missing dates leaves $1,090,916$ payloads. Requiring an on-chain match and a builder tag leaves the final panel of $1,048,429$ blocks. These are
relay-delivered blocks in our collection, not all Ethereum blocks; a builder
whose blocks reach the chain by another path is under-counted, and we return to
this in Section~\ref{sec:limitations}.

The bid archive covers 9-15 March 2026 and contains 368,817,916 relay records.
The Titan and Aestus feeds contain only 28\% and 45\% of the winning bids that
they delivered. We exclude these two feeds and retain 327,279,360 records from
Flashbots, Ultrasound, bloXroute Max-Profit, bloXroute Regulated, and Agnostic.
This is a coverage restriction, not a bid-quality filter. The same bid can
reach several relays, so we deduplicate relay copies and analyze
builder-public-key--slot observations, giving $2,263,965$ observations across
$50,400$ slots. Candidate signatures and the other bid statistics are calculated
within a builder public key and slot. We map keys to builder identities using
the public builder tags supplied with the relay data; the mapping is used only
for the reported builder-level summaries.

Execution traces let us observe direct payments to the coinbase addresses of
winning blocks. The extraction keeps successful, positive-value records with
both trace type and call type equal to \texttt{call}, where the recipient is
the block's coinbase address, and aggregates them by block, sender, and
coinbase address. Failed, reverted, zero-value, and non-call traces are
excluded. The trace alone does not identify the economic entity behind the
sender or distinguish the reason for a payment. The extraction contains
4,238,698 payment records from 11,519 paying addresses. Restricting to the
final tagged block panel and the seven main
builders leaves 10,488 addresses for the transition analysis over the same 178
usable days;
$1,946$ of them contribute at least one consecutive usable-day pair, producing
$47,199$ pairs in total. We refer to them as
\emph{paying addresses}, not as individual searchers or firms, because one
operator may use several addresses and one contract may be used by several
users.


\subsection{Aggregate Concentration and Direct-Payment Regimes}
Builder HHI is the sum of squared percentage block shares on the usual
$[0, 10,000]$ scale. Ideally, we would classify slots using the private value
available to each builder before bidding, but this information is not public.
Instead, we use the total direct payment to the winning block's coinbase
address as an observable proxy for realized payment value.  Let $p$ denote the realized direct payment in ETH. We define four regimes: dust ($p<0.001$), small ($0.001\leq p<0.01$), medium ($0.01\leq p<0.1$), and high ($p \geq 0.1$). These regimes are based on the direct payment observed in the winning block. This payment is not a measure of the total MEV opportunity in the slot
or of all the value captured in the block. Some value may appear through
priority fees, integrated operations, refunds, or off-chain arrangements
rather than  direct coinbase transfer. We also do not have access to how much
value was available to builders whose blocks did not win.

We use a chi-square test to examine whether builder shares differ across
direct-payment regimes and report Cramér's $V$ to measure the strength of this
association. We call a pair of builders a
\emph{rank reversal} when one has the higher within-regime share in one regime
and the other is higher in another, and we report separately how many reversals
involve a builder in the top two. We divide the sample on 4 January 2026, a
cutoff determined by the median block observation rather than the median
calendar day, and compare the 28 focal
builder-regime cells with Spearman's rank correlation. Because zero-payment blocks enter the dust regime by construction, we repeat the regime analysis after excluding them.

\subsection{Candidate signatures and probable repricing}
\label{sec:proxy}

A builder may submit many block hashes for the same slot. Counting hashes alone
does not tell us whether the builder constructed a different candidate or
updated a similar one. We therefore examine submissions separately within each
builder public key and slot. For this measure, the same block hash observed on
several relays is counted once. We then define a
coarse candidate signature using the parent hash, transaction count, and gas
used. Bids with the same values for these three fields have the same signature.

Let $N_{\mathrm{sig}}$ and $N_{\mathrm{hash}}$ denote the numbers of distinct candidate signatures and block hashes, respectively. We use $N_{\mathrm{sig}}$ to measure candidate breadth and define $R:=N_{\mathrm{hash}}/N_{\mathrm{sig}}$, the average number of distinct hashes per signature. Because different candidate blocks may share the same coarse signature, a high $R$ is consistent with frequent updates to similar candidates, including repricing, but does not identify price-only revisions.



As an auxiliary check, we examine 1,071,619 delivered blocks with complete
signature fields. Only $0.016\%$ share a transaction count and gas-used value with another delivered block, and we find no such match among 1.34 million same-builder pairs within 20 slots. Because this check uses delivered blocks rather than competing candidates within the same slot, we use $R$ only to compare within-signature hash changes across builders.

The timing analysis uses matched winning bids on the Ultrasound relay. For each
win, $t_{\mathrm{win}}$ is the earliest Ultrasound receipt of a bid that matches
the winner's public key and block hash and is within $10^9$ wei of the recorded
winning value. We then keep same-parent bids received no later than
$t_{\mathrm{win}}$. The final 100 milliseconds share is the fraction of the winning builder's retained bid records received in the corresponding window ending at $t_{\mathrm{win}}$; records received later are excluded. The prior-higher-bid
rate is the fraction of matched wins with a retained same builder,
same-parent bid more than $10^9$ wei above the matched winning
value. Winning headroom is the matched winning value minus the highest retained same parent bid from another builder group that does not exceed the winning
value by more than the tolerance, divided by the winning value.

\subsection{Realized payment relationships}
\label{sec:relationshipmeasure}

Let $Y_{sjt}$ be the total direct payment from address $s$ to builder $j$ on day $t$, summed over the blocks won by $j$. Let $W_{jt}$ be the number of blocks won by builder $j$ that day. A builder that wins more blocks gives an address more opportunities to make an observed payment to it. To account for this difference in exposure, we define $A_{sjt} = Y_{sjt} / W_{jt}$, 
for builder-days with $W_{jt}>0$. This is the address's payment to the builder  per builder win. For each address-day, the raw primary recipient is the builder with the largest $Y_{sjt}$, while the adjusted primary recipient is the builder with the largest $A_{sjt}$. The adjustment treats every builder win as an opportunity for the address's payment to be observed. This is only an exposure proxy: the address need not have had a relevant opportunity in every block the builder won. The ratio is also noisier when a builder has few wins and can change both the selected primary recipient and the resulting switch sample. We therefore use raw payments as the baseline definition and the per-win measure as a sensitivity analysis.

The two definitions matter in practice. They select a different primary
recipient on $24.3\%$ of address-days. When they differ, the raw definition picks Titan in $76.6\%$ of those cases and the per-win definition picks it in none of
them. Across the whole panel, Titan's share of primary recipients falls from
$65.4\%$ under the raw definition to $46.8\%$ under the per-win definition, while
beaverbuild rises from $2.3\%$ to $10.8\%$ and BTCS from $3.2\%$ to $10.1\%$. The
adjustment therefore changes the composition of primary recipients
substantially and systematically moves these cases away from Titan and toward
smaller builders. This is a further reason to read the adjusted rows as a
sensitivity analysis.

We use the consecutive usable-day pairs defined in
Section~\ref{sec:panels}. A switch occurs when an address's primary recipient
changes from day $t$ to the next usable day. This records a change in the
builder that receives the observed payment; it does not show that the address
changed an exclusive route or contract.

Conditional on a switch away from source builder $i$, we model the destination
builder $j$ among the other focal builders using a conditional-logit
specification~\cite{mcfadden1973conditional}:
\begin{equation}
 \Prb(J_{s,t+1}=j)=
 \frac{\exp\{\alpha_{ij}+\beta\log \bar S_{jt}\}}
 {\sum\limits_{k\ne i}\exp\{\alpha_{ik}+\beta\log \bar S_{kt}\}}
 \label{eq:choice}
\end{equation}
where $\bar S_{jt}$ is builder $j$'s average block share over the seven days
ending on the source day. The term $\alpha_{ij}$ captures stable differences in
how often switches from source builder $i$ go to destination builder $j$.
Because $\alpha_{ij}$ is fixed for each source--destination pair, $\beta$ is
estimated from changes over time in the destination builder's recent share.
In this equation, $\beta=1$ means that doubling recent share doubles the
destination odds, while $\beta=0$ means that changes in recent share are not
associated with those odds. Because destinations are constructed from
winner-conditioned payments, we use the value one only to describe the
equation, not as a benchmark for intended routing. Standard errors are
clustered by paying address and day to account for correlation among observations
from the same address or the same day~\cite{cameron2011}. The model is
descriptive: changes in builder quality over time could affect both market share
and the chance that a builder becomes the observed destination.

We report two versions of the switch rate. The \emph{address-weighted} rate
gives each qualifying address-day pair the same weight. The
\emph{value-weighted} rate instead weights each pair by the address's total
payment on the source day.

\section{A Stable Core and a Reordering Fringe}
\label{sec:regimes}


Titan, Flashbots/BuilderNet, and Quasar produce $92.7\%$ of the block panel; seven  focal builders produce 97.6\%. Aggregate HHI is 3,410. Regime HHI is 3,181 for dust, 4,200 for small, 3,768 for medium, and 3,101 for high-payment blocks. Concentration is high in every regime and is lowest in the high-payment regime.
\subsection{Builder shares and rank reversals}


Table~\ref{tab:regimes} reveals a stable ranking at the top of the pooled sample but extensive reordering among smaller builders. Titan and Flashbots/BuilderNet rank first and second in every regime. Among the five smaller builders, nine of the ten possible pairs reverse order across regimes; only Quasar and Eureka Builder retain the same ordering throughout.

\begin{figure}[t]
\centering
\includegraphics[width=\textwidth]{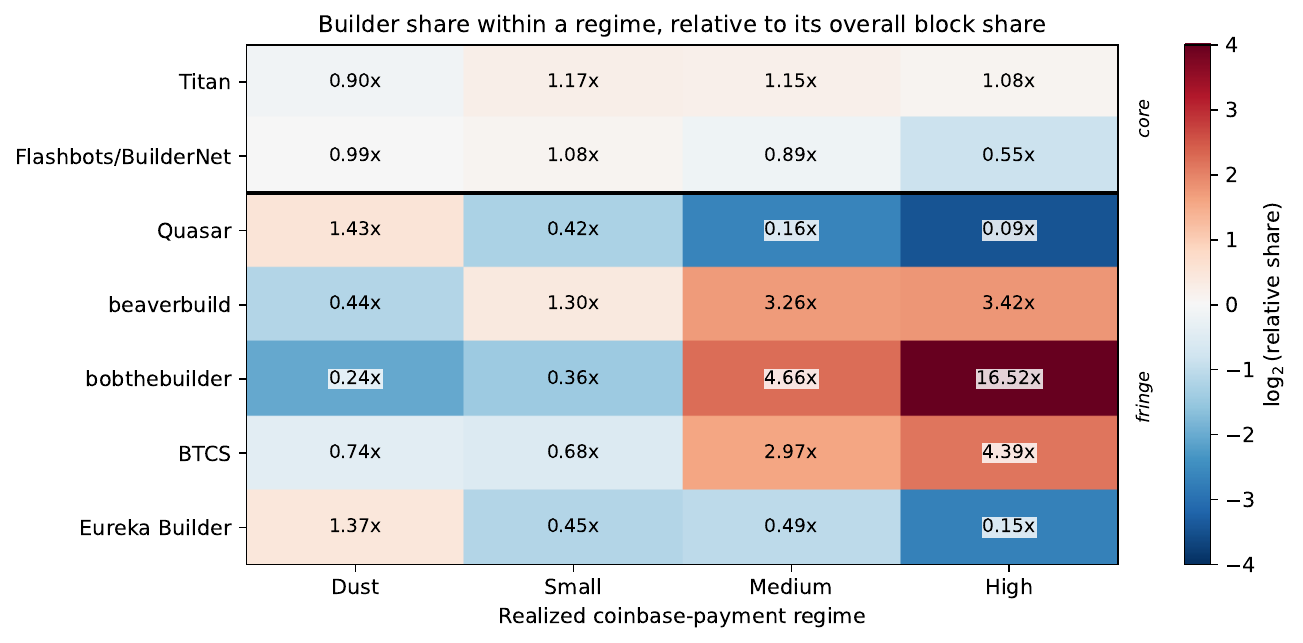}
\caption{Builder share in each direct-payment regime divided by the builder's overall
share. A value of one means that the regime share equals the overall share;
values above one indicate a larger share in that regime and values below one
a smaller share. The horizontal rule separates Titan and
Flashbots/BuilderNet from the five smaller focal builders. The color scale uses
the base-two logarithm of the ratio.}
\label{fig:regimeheat}
\end{figure}

\vspace{-5mm}
\begin{table}[ht]
\centering
\caption{Builder share within each direct-payment regime. Overall is the builder's share of all blocks in the panel. The rank column gives the builder's rank among the seven focal builders in dust, small, medium, and high, respectively. The horizontal rule separates Titan and Flashbots/BuilderNet from the five smaller focal builders.}
\label{tab:regimes}
\small
\setlength{\tabcolsep}{3.4pt}
\begin{tabular}{lrrrrrc}
\toprule
Builder & Overall & Dust & Small & Medium & High & Rank \\
\midrule
Titan & 47.15\% & 42.34\% & 54.96\% & 54.19\% & 50.84\% & 1/1/1/1 \\
Flashbots/BuilderNet & 31.05\% & 30.81\% & 33.67\% & 27.54\% & 17.21\% & 2/2/2/2 \\
\midrule
Quasar & 14.52\% & 20.70\% & 6.09\% & 2.35\% & 1.34\% & 3/3/6/6 \\
beaverbuild & 1.84\% & 0.81\% & 2.39\% & 5.99\% & 6.30\% & 6/4/3/5 \\
bobthebuilder & 0.58\% & 0.14\% & 0.21\% & 2.70\% & 9.58\% & 7/7/5/3 \\
BTCS & 1.50\% & 1.11\% & 1.02\% & 4.45\% & 6.59\% & 5/5/4/4 \\
Eureka Builder & 0.92\% & 1.26\% & 0.41\% & 0.45\% & 0.14\% & 4/6/7/7 \\
\midrule
All other builders & 2.44\% & 2.83\% & 1.26\% & 2.32\% & 7.99\% & \\
\midrule
Blocks & 1,048,429 & 636,201 & 294,715 & 97,312 & 20,201 & \\
\bottomrule
\end{tabular}
\end{table}
%
%
Figure~\ref{fig:regimeheat} complements the rank comparison by scaling each builder’s regime share by its overall share. A value of one indicates that the two shares are equal. Titan ranges from $0.90\times$ to $1.17\times$ and Flashbots/BuilderNet from $0.55\times$ to $1.08\times$, whereas bobthebuilder ranges from $0.24\times$ in dust to $16.52\times$ in high-payment blocks.


The gap between the second-ranked builder and the strongest smaller builder
also varies across regimes. In dust, Flashbots/BuilderNet leads Quasar by
10.11 percentage points, or $1.49\times$. In high-payment blocks, it leads
bobthebuilder by 7.63 points, or $1.80\times$. The gaps are much larger in the
two middle regimes: 27.58 points ($5.53\times$) in small and 21.55 points
($4.60\times$) in medium. For comparison, Flashbots/BuilderNet is
$53.5\times$ larger than bobthebuilder overall, but only $1.80\times$ larger
in high-payment blocks.
%
Titan and Flashbots/BuilderNet account for 78.2\% of all blocks together.
Their combined share is 73.1\% in dust, 88.6\% in small, 81.7\% in medium,
and 68.1\% in high-payment blocks.

\subsection{Association and Robustness Checks}

The chi-square test implies $\chi^2=124{,}714$ with 21 degrees of freedom
($p<0.001$), confirming that builder shares are not distributed in the same way across the four direct-payment regimes. Cramér's $V$ is 0.199 for the seven focal
builders and the ``other builders'' category.

We then check whether the pattern is similar in the two halves of the sample.
We split the sample on 4 January 2026, the date containing the median block
observation, and compare the 28 focal builder--regime cells. The Spearman rank
correlation between the two halves is 0.900 ($p<0.001$). The rankings are not
exactly the same, however. In the first half, Flashbots/BuilderNet slightly
exceeds Titan in medium-payment blocks (38.35\% versus 37.89\%). In the second
half, bobthebuilder exceeds Flashbots/BuilderNet in high-payment blocks
(11.66\% versus 10.40\%). The stable core therefore
describes the pooled six-month table, not every shorter period.

The core--fringe distance is more stable across the two periods. From dust
through high, the second-to-third share ratios are $1.35$, $8.58$, $3.87$,
and $2.22$ in the earlier period, and $1.61$, $3.30$, $4.92$, and $1.12$ in
the later period. In both periods, the gap is smaller in dust and high-payment
blocks than in the two middle regimes.


Zero-payment blocks enter the dust regime by construction and account for $12.9\%$ of it, potentially inflating some builders' dust shares. After excluding them, eight of the nine original rank reversals remain, none involving Titan or Flashbots/BuilderNet, and the earlier--later Spearman rank correlation remains high at 0.905. Quasar's share still falls from $18.62\%$ in dust to $1.34\%$ in high-payment blocks, while bobthebuilder's rises from $0.09\%$ to $9.58\%$.



The gap between the second-ranked builder and the strongest fringe builder
also remains after excluding zero-payment blocks. The ratio is 1.70 in
positive-payment dust and 1.80 in high-payment blocks, compared with 5.53
in small and 4.60 in medium. Removing zero-payment blocks lowers Quasar's
dust share, but the gap remains much narrower in dust and high-payment blocks
than in the two middle regimes.

The regime comparisons are descriptive: direct coinbase payments capture only part of block value, and the winning payment determines the observed regime. They therefore do not measure builder skill or performance under common opportunities.





\section{Builders Produce and Reprice Bids Differently}
\label{sec:bids}

The one-week bid archive shows that similar aggregate competition can arise from
different bidding processes. Table~\ref{tab:bidstyles} summarizes four
patterns. Titan, Flashbots/BuilderNet, and beaverbuild have per-slot medians of 343--611 candidate signatures and 520--1,006 distinct block hashes, with $R$ between
1.35 and 2.51. Quasar produces 12 signatures and 66 hashes with $R=5.60$.
Eureka Builder and BTCS use fewer signatures and show little within-signature
hash multiplication.

\vspace{-3mm}
\begin{table}[ht]
\centering
\caption{Candidate breadth and a probable-repricing proxy, March 9--15, 2026.
Values are medians across builder-public-key--slot observations from five
relays with nearly complete coverage. For $R$, we compute the ratio within
each slot and then take the median; it is not the ratio of the two medians
shown to its left. $R$ is comparative, not an exact count of price-only
revisions.}
\label{tab:bidstyles}
\small
\setlength{\tabcolsep}{4pt}
\begin{tabular}{>{\raggedright\arraybackslash}p{5.0cm}rrr}
\toprule
Builder(s) & $N_{\mathrm{sig}}$ & $N_{\mathrm{hash}}$ & $R$ \\
\midrule
Titan, Flashbots/BuilderNet, beaverbuild & 343--611 & 520--1,006 & 1.35--2.51 \\
Quasar & 12 & 66 & 5.60 \\
bobthebuilder & 27 / 29$^{\dagger}$ & 30 / 480$^{\dagger}$ & 1.00 / 16.55$^{\dagger}$ \\
Eureka Builder, BTCS & 92--106 & 107--112 & 1.02--1.08 \\
\bottomrule
\end{tabular}
\par\smallskip
\raggedright\scriptsize $^{\dagger}$First value: all slots; second value: won
slots, of which bobthebuilder has only 79 with full coverage. Every won-slot
statistic reported for bobthebuilder rests on that sample and should be read as
indicative rather than as a precise estimate.
\end{table}


Titan's median candidate-signature count rises from 274 in lost slots to 442 in won slots, while $R$ changes little. For bobthebuilder, the count remains similar (27 versus 29), but $R$ rises from 1.00 to 16.55 in its 79 won slots. Titan's wins therefore coincide with greater candidate breadth, whereas bobthebuilder's coincide with more within-signature hash changes. These are conditional associations because slot value may affect both bidding behavior and winning.

\begin{figure}[ht]
\centering
\includegraphics[width=\textwidth]{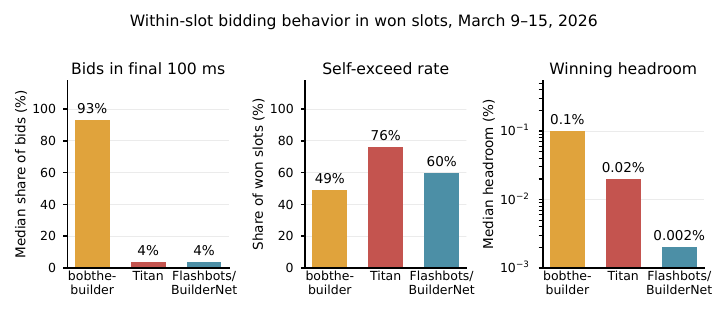}
\caption{Within-slot behavior in matched Ultrasound wins. The 100-ms window
ends at the earliest receipt matching the winning bid; later bids are excluded.
The middle panel reports the share of matched wins with a retained same-builder
bid above the matched winning value, not an upward revision into that value.
Headroom is plotted on a log scale. Every bobthebuilder value rests on 79
matched wins.}
\label{fig:withinslot}
\end{figure}

Timing provides another contrast. Figure~\ref{fig:withinslot} compares matched
Ultrasound wins for three builders. A median 93\% of bobthebuilder's retained
bids arrive during the 100 milliseconds ending at the matched winning-bid
receipt, against 4\% for Titan and Flashbots/BuilderNet. In 49\% of
bobthebuilder's matched wins, an earlier or simultaneous retained bid from the
same builder is above the matched winning value; conditional on this event, the
median excess is 9.8\%. The corresponding rates are 76\% for Titan and 60\%
for Flashbots/BuilderNet, with smaller conditional median excesses of 2.6\%
and 0.78\%. Median winning headroom is 0.1\% or less for all three.
\vspace{-4mm}

The bid data provide a different type of evidence. Regime shares show where a
builder appears more often among winning blocks, while $N_{\mathrm{sig}}$ and
$R$ describe features of its bidding behavior. We do not use these measures to
rank builders by sophistication. A large number of candidate signatures may
come from greater computing capacity, different algorithms, or access to more
varied order flow. Likewise, a high $R$ is consistent with repeated updates to
similar candidates, but the coarse signature cannot prove that every update is
price-only. The relay data do not tell us which explanation is responsible.

The bid panel covers only seven days. Its HHI is close to the six-month
average, but one week is too short to treat these bidding patterns as permanent
builder characteristics. We therefore use this panel only as short-window
evidence that builders differ in how they compete.

\section{Payment Relationships and Recent Builder Share}
\label{sec:relationships}

We next examine changes in the primary payment recipient of each paying address.
Only 1,946 of the 10,488 paying addresses contribute a consecutive usable day pair, and the most active 5\% of all 10,488 addresses account for 81.7\% of all
pairs; the transition results therefore mainly reflect recurrent payers. We first ask how often primary
recipients change and whether switching differs with payment size, then examine
whether recent builder share is associated with the destination of a switch.

\subsection{Switching and payment size}

Table~\ref{tab:switch} separates address counts from economic weight. Under the
raw definition, 38.4\% of 47,199 consecutive usable-day pairs change
primary recipient; weighting each pair by the address's source-day total payment
reduces this to 12.9\%. Per-win adjustment changes which recipient is primary
and raises the address-weighted rate to 49.8\%, with a value-weighted rate of
32.6\%. Many small relationships move; large ones are much more stable, under
either definition of primary.
\vspace{-4mm}
\begin{table}[ht]
\centering
\caption{Day-to-day changes in the primary realized payment recipient. The value-weighted column weights each consecutive pair by the address's total payment on the source day.}
\label{tab:switch}
\small
\setlength{\tabcolsep}{7pt}
\begin{tabular}{p{3.4cm}rrr}
\toprule
Primary definition & Pairs & Address-weighted & Value-weighted \\
\midrule
Raw daily payment & 47,199 & 38.4\% & 12.9\% \\
Payment per builder win & 47,199 & 49.8\% & 32.6\% \\
\bottomrule
\end{tabular}
\end{table}

\begin{figure}[ht]
\centering
\begin{tikzpicture}
\begin{axis}[
  width=0.82\textwidth,height=5.1cm,
  xmin=1,xmax=10,xtick={1,...,10},
  ymin=0.10,ymax=0.53,
  ytick={0.1,0.2,0.3,0.4,0.5},
  yticklabels={10\%,20\%,30\%,40\%,50\%},
  scaled y ticks=false,
  xlabel={Source-day payment decile},
  ylabel={Switch rate},
  grid=major,
  legend style={at={(0.5,-0.31)},anchor=north,legend columns=2,draw=none},
]
\addplot+[mark=*,thick] coordinates {
 (1,0.4951) (2,0.4515) (3,0.4354) (4,0.4076) (5,0.3888)
 (6,0.3564) (7,0.3511) (8,0.3523) (9,0.3388) (10,0.2653)
};
\addlegendentry{Address weighted}
\addplot+[mark=square*,thick,dashed] coordinates {
 (1,0.4852) (2,0.4497) (3,0.4327) (4,0.4026) (5,0.3869)
 (6,0.3522) (7,0.3484) (8,0.3551) (9,0.3381) (10,0.1234)
};
\addlegendentry{Value weighted within decile}
\end{axis}
\end{tikzpicture}
\caption{Raw-primary switch rates by source-day payment decile. Each decile
contains about 4,720 consecutive active address-day pairs. The address-weighted
series averages to the 38.4\% overall rate in Table~\ref{tab:switch}.}
\label{fig:deciles}
\end{figure}
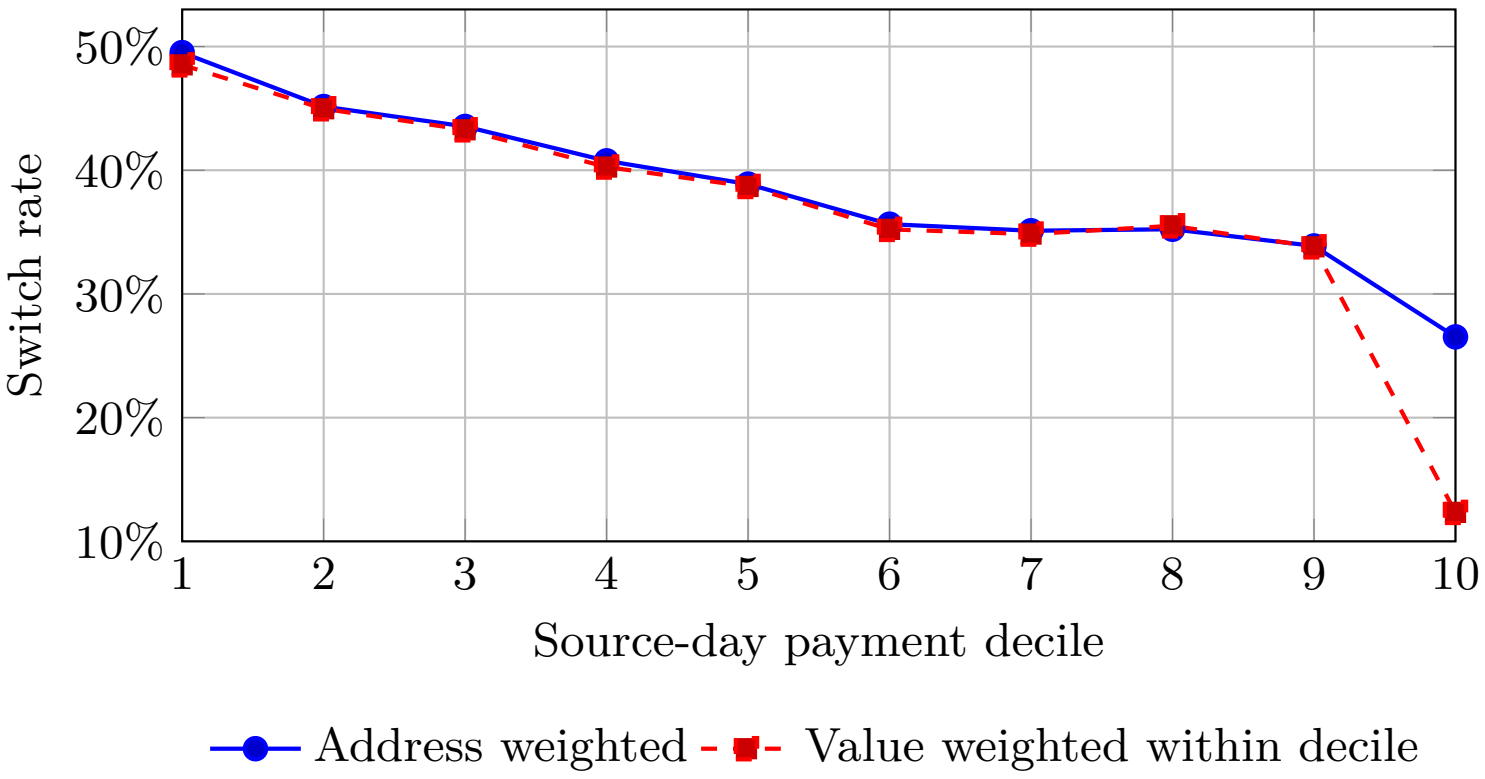

Figure~\ref{fig:deciles} shows the same result without a model. Sorting source
days by the address's total payment, the address-weighted switch rate falls from
49.5\% in the lowest decile to 26.5\% in the highest. Within the highest decile,
value weighting lowers it further to 12.3\%, and because that decile holds almost
all the ETH it is what drives the aggregate value-weighted rate in
Table~\ref{tab:switch}.

\subsection{Recent share and switch destinations}

Table~\ref{tab:beta} reports the estimated relationship between a builder's
recent block share and the odds that a switching address moves to it. Using raw
payments, our baseline estimate is $\hat\beta=0.715$ with destination effects
and 0.707 with directed source--destination effects. Dividing payments by the
builder's daily wins results in 0.380 and 0.366 under the corresponding controls.
The like-for-like comparisons therefore show that the normalization accounts
for most of the difference, while the change in controls accounts for much
less. Raw and adjusted payments also
select different primary recipients and different switch samples, so we treat
the adjusted rows as sensitivity analyses rather than as replacements for the
raw-payment result.

All four estimates are positive, but their size changes with the payment
normalization. Under like-for-like directed-pair controls, a doubling of recent
builder share is associated with 63.2\% higher destination odds using raw
payments, compared with 28.9\% in the adjusted specification.
\vspace{-4mm}
\begin{table}[ht]
\centering
\caption{Estimated association between a destination builder's trailing
seven-day block share and the odds that a switching address moves to it.
Intervals use standard errors clustered by day and paying address. The final
two rows split the sample at 4 January 2026.}
\label{tab:beta}
\scriptsize
\setlength{\tabcolsep}{3.7pt}
\begin{tabular}{llrrr}
\toprule
Primary measure & Controls / restriction & Switches & $\hat\beta$ & 95\% CI \\
\midrule
Raw payment (baseline) & Destination effects & 18,135 & 0.715 & [0.607, 0.823] \\
Raw payment & Directed pair effects & 18,135 & 0.707 & [0.598, 0.815] \\
Per-win adjusted & Destination effects & 23,511 & 0.380 & [0.305, 0.455] \\
Per-win adjusted & Directed pair effects & 23,511 & 0.366 & [0.294, 0.438] \\
Per-win adjusted & Pair effects; at least 0.001 ETH & 1,064 & 0.242 & [0.057, 0.426] \\
Per-win adjusted & Destination effects; at least 0.01 ETH & 166 & 0.440 & [0.051, 0.830] \\
\midrule
Per-win adjusted & Pair effects; earlier period & 9,759 & 0.395 & [0.287, 0.503] \\
Per-win adjusted & Pair effects; later period & 13,752 & 0.234 & [0.056, 0.413] \\
\bottomrule
\end{tabular}
\end{table}

The adjusted directed-pair estimate also differs between the two periods. It is
0.395 in the earlier period and 0.234 in the later period. We therefore do not
treat the pooled magnitude as fixed over time. Both estimates remain positive.

We obtain a similar result when small source-day payments are removed. Requiring
at least 0.001~ETH gives an estimate of 0.242 on 1,064 switches. With a
0.01~ETH threshold, the estimate is 0.440 on 166 switches. These samples are
much smaller and the intervals are wider, especially at the higher threshold.
We therefore use them only to check whether the positive association is driven
by the smallest payments. The 0.01-ETH row uses destination effects rather than
directed-pair effects because only 166 switches remain. We therefore do not
estimate the richer pair-effects specification in this small sample, and the
row is not directly comparable with the directed-pair rows.

\subsection{Interpreting the estimate}

The raw-payment and per-win measures answer related but different descriptive
questions. The raw measure records which builder receives the most observed
payment from an address. It can reflect the fact that frequent winners give us
more opportunities to observe a payment. The adjusted measure divides by all
daily builder wins, even though the address may not have had a relevant
opportunity in every one of those blocks. It can also be noisy for builders
with few wins. For these reasons, neither 0.715 nor 0.366 should be read as the
causal effect of market share on routing.

A builder with no wins on a given day cannot appear as a destination in our
payment data. This winner conditioning may affect the estimate in either
direction, so we do not interpret either estimate as a bound on the response
of intended routing to market share.

Existing models study feedback between order flow and winning~\cite{capponi2024,wang2025} or the within-slot interaction between private flow and top-of-block MEV~\cite{gupta2023}, but none directly estimates the coefficient in Equation~\eqref{eq:choice}. Although $\beta=1$ means that doubling recent share doubles destination odds, winner conditioning prevents us from treating one as a benchmark for intended routing or using the estimates to predict future builder shares. Our estimates instead describe a positive association between recent share and observed switch destinations whose magnitude changes when payments are adjusted for daily wins.




\section{Limitations}
\label{sec:limitations}

Our direct-payment regimes are defined using winning blocks. We do not observe the value available to each builder before the auction ends or what losing builders could have produced. Direct payments to the winning block's coinbase address also omit priority fees, off-chain payments, and refunds, while value in losing proposals is unobserved. The regime results therefore describe observed winning blocks; they do not show that builders faced the same opportunities or that a high share in one regime reflects greater expertise. Removing zero-payment blocks addresses one concern about the dust regime but not this selection problem.

Our block coverage is also incomplete. The block panel contains payloads
delivered through the public MEV-Boost relays in our collection rather than all
Ethereum blocks. Builder labels are based on public keys and may occasionally
combine separate operations or split the same operation across labels. The
six-month sample also represents one period of the builder market, so the same
shares and rankings need not persist in a different period.

The bid data have an additional limitation because they cover only seven days.
Candidate breadth and probable repricing may therefore not represent longer-run
builder behavior. The coarse signature also does not identify the transaction
set, so distinct same-key, same-slot candidates can be grouped if they happen
to share a parent hash, transaction count, and gas total. We consequently use
$R$ as a comparative proxy, not as a count or fraction of price-only revisions.
The timing analysis is narrower still: it uses matched wins on the Ultrasound
feed, so the reported receipt-time patterns need not generalize to other relays.
The results should not be read as permanent builder strategies.

The payment-relationship analysis has its own measurement limits. A paying
address is not necessarily one searcher or one firm: the same operator may use
several addresses, and one address or contract may represent several users. Our
transition sample also follows only cases in which the same address pays on two
consecutive usable days. Of the 10,488 paying addresses, 1,946 contribute at
least one such pair, and the most active 5\% of all 10,488 addresses account
for 81.7\% of all pairs.
It therefore does not describe periods of inactivity, entry, or exit.

The raw-payment measure gives frequent winners more chances to receive an
observed payment. The per-win adjustment is an imperfect exposure proxy and is
noisy when a builder has few wins. A builder with no wins on a given day also
cannot appear as an observed destination. We do not know how these features
move the estimated coefficient. The directed-pair effects account for stable
differences between source-destination pairs, but they do not control for
changes in builder quality, outages, or other common market conditions. We
therefore report 0.715 for the raw-payment definition and 0.366 for the adjusted
directed-pair definition, and interpret both as associations in observed
payments rather than causal effects on intended routing.



\section{Conclusion}\label{sec:sec_conclusion}

Ethereum block building is not well described by aggregate concentration alone,
and it is also not well described as a fluid stratified market. Three builders
produce 93\% of the relay blocks in our sample. Sorting blocks by the direct
payment they contain, nine of 21 focal-builder pairs reverse rank, the pattern
survives dropping blocks with no payment at all, and in the pooled table none of
those reversals involves either of the two builders that hold 78\% of the
market. The oligopoly therefore has a stable core and a reordering fringe. The
second-place builder's lead over the strongest fringe builder is also much
smaller at the two payment tails than in the middle regimes, a contrast that
appears in both periods. The subperiod ranks are not fixed: in the later period,
bobthebuilder moves ahead of Flashbots/BuilderNet in high-payment blocks.

Builders also differ in how they bid. Some submit many candidate signatures,
while others show more probable repricing within a signature or place
more of their bids near the matched winning-bid receipt. The payment data show that larger payment
relationships switch primary recipients less often. Recent builder share is
also positively associated with the destination of observed switches. The
coefficient is 0.715 with raw payments and 0.366 after normalizing payments
by daily builder wins and adding directed-pair effects. This difference shows
that the size of the association depends on how winner exposure is handled.
We treat both estimates as descriptive because we observe payments only in
winning blocks and cannot see where paying addresses intended to route. Data on losing proposals and builder order flow could help distinguish differences in access to order flow from differences in how builders construct and price their bids.


\typeout{MAINENDPAGE=\thepage}

\appendix

\section{Additional Regime Statistics}

The table below compares each builder's presence in high-payment and dust
blocks. An odds ratio above one means that the builder appears relatively more
often in high-payment blocks, while a value below one means that it appears
relatively more often in dust blocks. The 95\% intervals are obtained by
resampling calendar weeks. Titan's interval includes one, so its relative
presence is similar in the two regimes. The other six builders show a clearer difference between high-payment
and dust blocks. For builder $b$, the odds ratio is
\[
 \mathrm{OR}_b=
 \frac{n_{b,H}/n_{\neg b,H}}{n_{b,D}/n_{\neg b,D}},
\]
where $H$ and $D$ denote the high and dust regimes and $\neg b$ denotes all
other builders.

\begin{center}
\small
\textbf{High-versus-dust odds ratios with week-bootstrap 95\% intervals.}
\par\medskip
\setlength{\tabcolsep}{10pt}
\begin{tabular}{lrrr}
\toprule
Builder & Odds ratio & 2.5\% & 97.5\% \\
\midrule
Titan & 1.41 & 0.88 & 2.12 \\
Flashbots/BuilderNet & 0.467 & 0.319 & 0.682 \\
Quasar & 0.052 & 0.040 & 0.067 \\
beaverbuild & 8.25 & 5.15 & 12.28 \\
bobthebuilder & 73.55 & 55.03 & 101.33 \\
BTCS & 6.30 & 4.87 & 8.08 \\
Eureka Builder & 0.109 & 0.047 & 0.214 \\
\bottomrule
\end{tabular}
\end{center}

\section{Relationship Estimator Details}

For each switch event $e$ the available set contains the six focal builders other
than its source. The conditional log-likelihood is
\[
 \ell(\alpha,\beta)=\sum_e\left[
 \alpha_{i_ej_e}+\beta\log\bar S_{j_et_e}
 -\log\sum_{k\ne i_e}
 \exp\{\alpha_{i_ek}+\beta\log\bar S_{kt_e}\}\right].
\]
One destination effect is omitted within each source choice set. The model is
maximized with analytical scores. The two-way sandwich covariance combines score
sums by day and by address and subtracts their intersection. Trailing shares are
floored at $10^{-7}$ before logs are taken, which binds only for Eureka Builder
on two early windows.

The directed-pair estimate is identified by changes in a destination's trailing share
within the same directed source--destination pair. Destination effects absorb
persistent popularity; directed pair effects additionally absorb stable network
structure, such as the frequent movement between Titan and Flashbots/BuilderNet.
Neither specification absorbs time-varying destination quality, which is why we
describe the coefficient as an association rather than as a causal effect.

\section{Coverage of the Transition Sample}
\label{app:coverage}

Table~\ref{tab:coverage} counts consecutive usable-day pairs per paying
address. Addresses with payments but no such pair receive a zero. Quantiles use
the nearest observed count.

\begin{table}[th]
\centering
\caption{Distribution of consecutive usable-day pairs per paying address.}
\label{tab:coverage}
\small
\setlength{\tabcolsep}{8pt}
\begin{tabular}{lrr}
\toprule
Statistic & All paying addresses & Contributors only \\
\midrule
Addresses & 10,488 & 1,946 \\
Mean & 4.50 & 24.25 \\
25th percentile & 0 & 2 \\
Median & 0 & 7 \\
75th percentile & 0 & 28 \\
90th percentile & 6 & 77 \\
95th percentile & 24 & 114 \\
Maximum & 177 & 177 \\
\bottomrule
\end{tabular}
\end{table}

Among all paying addresses, 8,542 have zero pairs, 403 have exactly one, and
216 have exactly two; 1,117 have at least five, 867 at least ten, and 467 have
at least thirty. Ranked by pair count, the most active 105 addresses (the top
1\%) contribute 32.9\% of all pairs; the top 525 (5\%) contribute 81.7\%; and
the top 1,049 (10\%) contribute 96.0\%. Among the 1,946 contributors alone,
the corresponding shares are 7.5\%, 31.3\%, and 51.1\%.

\end{document}